\documentclass[conference]{IEEEtran}

\usepackage{cite}
\usepackage{amsmath,amssymb,amsfonts}
\usepackage{algorithmic}
\usepackage{algorithm}
\usepackage{graphicx}
\usepackage{booktabs}
\usepackage{array}
\usepackage{url}
\usepackage{makecell}
\usepackage{multirow}
\usepackage{comment}
\usepackage{array}
\usepackage{booktabs}
\usepackage{tabularx}
\usepackage{comment}
\usepackage{stfloats}
\usepackage{float}
\usepackage{tcolorbox}
\usepackage{soul}
\usepackage{hyperref}
\usepackage{eso-pic}

\tcbuselibrary{skins,breakable}
\definecolor{peNavy}{RGB}{31,78,121}
\definecolor{agentBlue}{RGB}{68,114,196}
\definecolor{promptBg}{RGB}{248,250,252}
\definecolor{HeaderBlue}{RGB}{230,238,248}
\definecolor{RowGray}{RGB}{248,248,248}
\newcounter{promptbox}
\NewDocumentEnvironment{agentbox}{O{agentBlue} m m}{%
  \begin{tcolorbox}[
    enhanced,breakable,sharp corners=all,
    colback=promptBg,colframe=#1,colbacktitle=#1,
    coltitle=white,fonttitle=\bfseries\small,title={#2},
    boxrule=0.7pt,titlerule=0pt,
    toptitle=3pt,bottomtitle=3pt,
    left=4pt,right=4pt,top=4pt,bottom=4pt,
    fontupper=\footnotesize,
    before upper={\refstepcounter{promptbox}\label{#3}}]%
}{%
  \end{tcolorbox}%
}

\title{Multi-Agent Zero Trust Framework for \\Cyber Attacks Detection and Mitigation}

\author{%
  \IEEEauthorblockN{Shovan Roy\IEEEauthorrefmark{1}, Lopamudra Praharaj\IEEEauthorrefmark{2}, and Maanak Gupta\IEEEauthorrefmark{1}}
  \IEEEauthorblockA{\IEEEauthorrefmark{1}Department of Computer Science,
    Tennessee Tech University, Cookeville, TN, USA\\
    sroy42@tntech.edu, mgupta@tntech.edu}
  \IEEEauthorblockA{\IEEEauthorrefmark{2}Department of Computer Science, University of North Carolina Pembroke, Pembroke, NC, USA\\
    lopamudra.praharaj@uncp.edu}
}

\begin{document}
\AddToShipoutPictureBG*{%
  \AtPageUpperLeft{%
    \raisebox{-1.35cm}{%
      \makebox[\paperwidth][c]{%
        \footnotesize\itshape
        This paper is accepted at the 2026 IEEE International Conference on Big Data (IEEE BigData 2026).%
      }%
    }%
  }%
  \AtPageLowerLeft{%
    \raisebox{0.85cm}{%
      \makebox[\paperwidth][c]{%
        \parbox{0.88\textwidth}{%
          \scriptsize\centering
          \textcopyright~2026 IEEE. Personal use of this material is permitted. Permission from IEEE must be obtained for all other uses, including reprinting/republishing this material for advertising or promotional purposes, collecting new collected works for resale or redistribution to servers or lists, or reuse of any copyrighted component of this work in other works.%
        }%
      }%
    }%
  }%
}
\maketitle
\begin{abstract}
Zero Trust Architecture (ZTA) requires continuous verification of users and devices to maintain secure access to network resources. However, many existing approaches primarily evaluate trust when access is first granted, leaving active sessions vulnerable to attacks that occur afterward. Recently, Roy et al. \cite{roy2026agenticztamultiagentarchitectureautonomous} proposed Agentic-ZTA, a multi-agent  architecture, and established how Agentic AI can be used for Zero trust enforcement. This paper extend Agentic-ZTA framework to support continuous cyber attack detection and autonomous mitigation. 
The framework uses a Policy Engine (PE) agent to coordinate specialized core and supporting agents that monitor active sessions and assess security conditions.
Each agent uses Retrieval-Augmented Generation (RAG) to retrieve relevant security policies, system logs, and cyber threat intelligence to support its decisions. We evaluate the framework on a simulated Internet of Battlefield Things (IoBT)\cite{abdelzaher2018iobt} testbed consisting of four representative attack scenarios. Across 602 evaluation samples covering four attack scenarios, Agentic-ZTA achieves an overall detection accuracy of 95.7\% and an F1-score of 96.2\%, with 97.7\% recall and a false positive rate of 6.9\%.  These results show that Agentic-ZTA can detect and respond to threats that emerge after initial authorization.

\end{abstract}


\section{Introduction and Motivation}
\label{sec:intro}
Zero Trust Architecture (ZTA)~\cite{rose2020nist} is a
cybersecurity framework based on the principle of
``never trust, always verify.'' Unlike traditional security
models, ZTA does not grant implicit trust to users,
devices, or services based on their network location,
organizational affiliation, or ownership. Instead, it
protects critical resources, such as devices, services,
workflows, and network accounts, by enforcing least-privilege
access, fine-grained authorization, and dynamic security
policies~\cite{ameer2024ztaiot,ameer2022bluesky,
katsis2025zt,11080569,chandramouli2023zta}.  However, Zero Trust is not limited to initial access
authorization. It also requires continuous monitoring of active sessions, with reauthentication
or reauthorization performed when security conditions
change~\cite{borchert2025implementing}.

These requirements create a close relationship between attacks detection and access control. An access decision is only as informative as the evidence available to the decision process, and an initially legitimate session may subsequently exhibit behavior that needs further investigation or access restriction. National Institute of Standards and Technology(NIST) therefore identifies threat intelligence, activity logs, identity information, and asset-security posture as relevant inputs to Zero Trust policy decisions\cite{rose2020nist}. It also outlines a continuous cycle of assessing threats, adjusting security controls, and reevaluating trust during ongoing communication. The resulting architectural challenge is not simply to classify an individual request as allow or deny, but to translate evolving security observations into timely, evidence-supported decisions about continued access.

In our prior work, we introduced Agentic-ZTA, a multi-agent framework that operationalizes the NIST Policy Decision Point (PDP)-Policy Enforcement Point (PEP) control loop with LLM agents for autonomous Zero Trust access control decisions\cite{roy2026agenticztamultiagentarchitectureautonomous}.A Policy Engine (PE) agent orchestrates two groups of
specialized agents: 1) Core agent which may include Identity
Management agent, Public Key Infrastructure (PKI) agent, and
Threat Detection agent  2) Supporting agent which may include
Data Access Policy agent, Security Information and Event Management (SIEM) agent, Continuous Diagnostics and
Mitigation (CDM) agent, Compliance agent, and Activity and
Logs Monitoring agent. At first, core agent(s) evaluate the request. A DENY from  a core agent is enforced immediately. If no DENY from core agents, supporting agent(s) are invoked, and a confidence-weighted trust algorithm fuses all agent trust evaluation to reach a decision\cite{roy2026agenticztamultiagentarchitectureautonomous}.
This framework, like other LLM-driven access control systems, evaluates trust only at the moment access is requested\cite{roy2025agenticcyber, rubiomedrano2024pairing, cheng2025say}. Policy reasoning stops once a session is authorized. This leaves two gaps:
\begin{enumerate}
    \item \textbf{Reasoning stops at approval.} An entity that passes every security check at initial authorization can become compromised later in the session. For example, a device with a valid initial posture may experience firmware integrity failure minutes afterward. Static, one-time decisions cannot detect subsequent security failures, such as runtime firmware tampering or posture drift\cite{de2021toctou}.
    \item \textbf{Lack of autonomy.} Current LLM-driven security systems cannot initiate containment or coordinate multi-step remediation across a live session \cite{zisad2026llmac}.
\end{enumerate}

This paper extends  one-time access decision into autonomous attack detection over the life of a session. We reuse the PE agent as orchestrator and the core-and-supporting agent structure. Instead of evaluating a request once at initial access, the PE agent do scheduled check-ins. If no core agent detects an attack, the PE agent invokes the supporting agents. All invoked agents' assessments are combined using the confidence-weighted trust algorithm. A fused trust score at or above the zone threshold means no attack is identified and the session continues. A score below the threshold, or an explicit DENY from any core agent, triggers immediate isolation. This turns the Zero-trust access-control decision loop into a continuous monitoring loop that re-evaluates trust continuously, not only at session start.

To ground agent reasoning in verifiable evidence and reduce hallucinations, we integrate Agentic AI\cite{kshetri2025transforming} with Retrieval-Augmented Generation (RAG)~\cite{lewis2020rag}. RAG retrieves top-$k$ relevant policy and cyber threat intelligence (CTI) from a vectorized knowledge base at inference time, reducing hallucination and keeping agent assessments current with live telemetry. Beyond decision-making, agents can autonomously invoke tools to isolate compromised sessions, revoke certificates, or flag suspicious entities for further review once an attack is confirmed. This enables rapid threat mitigation and automated security enforcement without relying on manual intervention~\cite{yao2023react,deng2025aiagents}.

Our design is motivated by three research questions:
\begin{itemize}
  \item \textbf{RQ1:} Can the multi-agent architecture be extended to continuous session monitoring and detecting emerging threats and mitigating attacks?
    \item \textbf{RQ2:} Can AI agents make auditable and explainable decisions to support autonomous threat detection?
  \item \textbf{RQ3:} Is the inference latency introduced by multi-agent orchestration low enough for real-time attack detection?
\end{itemize}

The key contributions of this work are as follows:
\begin{enumerate}
    \item We extend Agentic-ZTA\cite{roy2026agenticztamultiagentarchitectureautonomous} to autonomous attack detection by grounding multi-agent reasoning with integrating real-time telemetry and threat intelligence.
    \item We present a threat model with four representative attack scenarios, each involving legitimately provisioned entities whose malicious activity can only be detected and mitigated through continuous, multi-dimensional evidence correlation.
    \item We evaluate Agentic-ZTA across these four scenarios reporting accuracy, precision, recall, F1 and false positive rate.
    \item We calculate round-trip latency, PE processing time, and throughput across concurrency levels to assess whether the continuous-monitoring loop is feasible for real-time deployment in a representative IoBT use case.
\end{enumerate}

The remainder of this paper is organized as follows. Section-\ref{sec:related} reviews background and related work on Zero Trust Architecture, RAG-grounded policy reasoning, multi-agent systems for cyber defense, and reviews the Agentic-ZTA architecture. Section-\ref{sec:threatmodel} defines the adversary model and threat taxonomy. Section-\ref{sec:threatscenarios} presents four representative threat scenarios on an IoBT testbed. Section-\ref{sec:eval} reports detection performance results. Section-\ref{sec:conclusion} concludes the paper.

\section{Background and Preliminaries} 
\label{sec:related}

\subsection{Zero Trust Architecture}
The NIST Zero Trust Architecture (ZTA) defines a security
model in which access decisions are based on identity,
device posture, security policies, and contextual
information\cite{rose2020nist}. The architecture consists
of the main logical components: the Policy Engine (PE),
 and Policy Enforcement Point
(PEP). The PE evaluates access requests using a trust
algorithm, while the PEP controls access to protected
resources based on the decisions received\cite{rose2020nist}.
The PE relies on supporting information sources, including
identity management systems, Public Key Infrastructure
(PKI), Security Information and Event Management (SIEM),
Continuous Diagnostics and Mitigation (CDM), threat
intelligence, and network activity logs. These sources
provide security information for risk-based access
decisions and continuous trust reassessment
~\cite{borchert2025implementing}. This architecture
supports fine-grained access control and dynamic policy
enforcement across enterprise, cloud, and IoT environments
\cite{ameer2024ztaiot,ameer2022bluesky,katsis2025zt,
chandramouli2023zta,nsa2021zt,ward2014beyondcorp}.
 Consequently,
ZTA has become the dominant access-control
paradigm for enterprise, cloud, and operational environments, codified in
U.S.\ federal policy and adopted across regulated
industries\cite{nsa2021zt,ward2014beyondcorp}.
Its core requirement is: every access request must be authenticated, authorized, and continuously re-evaluated through a PDP-PEP control loop, with no trust granted implicitly on the basis of network location  or prior authorization state.

\subsection{Retrieval-Augmented Generation (RAG) and Policy Grounding}
 
Lewis et al.~\cite{lewis2020rag} introduced Retrieval-Augmented Generation (RAG), which grounds language model outputs in retrieved external knowledge, providing a mechanism for improving factual accuracy. However, LLM-based security applications remain vulnerable to hallucinations and inconsistent outputs, raising concerns about the reliability of automated security decisions~\cite{yao2024llmsecurity}. To address these challenges, Agentic-ZTA~\cite{roy2026agenticztamultiagentarchitectureautonomous} employs  top-$k$ vector retrieval from a policy knowledge base and greedy decoding (temperature~$=0$) during agent inference. The former provides relevant policy evidence for decision-making, while the latter reduces randomness in generated responses. Together, these mechanisms promote more consistent and evidence-grounded agent assessments.

\subsection{Multi-Agent Systems for Autonomous Cyber Defense}

Multi-agent systems (MAS) distribute reasoning and operational tasks across specialized autonomous agents, each maintaining domain-specific operational contexts~\cite{cardoso2021review}. In cybersecurity, MAS architectures have been applied to intrusion detection~\cite{zhang2023marl}, network traffic classification, and automated incident response. Early designs relied heavily on static rule engines. Subsequent work replaced these with reinforcement learning (RL) and multi-agent RL (MARL) algorithms~\cite{hammar2022marl}. However, RL-based approaches show critical drawbacks in security-sensitive deployments. Formulating well-calibrated reward functions is challenging, sparse feedback delays training convergence, and learned policies frequently fail to generalize against unseen attack scenarios\cite{apruzzese2023ml,arp2023ml}.

Deng et al.\cite{deng2025aiagents} surveyed vulnerabilities specific to LLM-driven agent deployments, identifying prompt injection, knowledge-base poisoning, and orchestration-layer hijacking as primary threat vectors. Agentic-ZTA\cite{roy2026agenticztamultiagentarchitectureautonomous} reduces hallucination by grounding agent
assessments in domain-specific policies retrieved
from a vector knowledge base and employing greedy
decoding to improve response consistency. Each agent evaluates security evidence, including
relevant policies and telemetry to support
evidence-based access decisions.

Beyond reasoning, separation of duties is a fundamental security principle in multi-agent threat detection. Rather than allowing a single agent to independently authorize access, security decisions should incorporate assessments from multiple specialized agents. This approach follows the separation-of-duties principle established in role-based access control (RBAC), which distributes responsibilities to reduce the risk of misuse, fraud, and single-point compromise \cite{sandhu1994access,simonzurko1997sod,botha2001sod}.

Agentic-ZTA enforces this separation directly within its orchestration workflow. Discrete detection tasks, including identity verification, cryptographic validation, behavioral anomaly tracking, and policy checks are decoupled into specialized autonomous agents. To ensure a default-deny policy, any core agent that flags a confirmed attack triggers immediate enforcement. Clearing a request as benign requires multi-agent consensus through formal trust algorithm. Consequently, a compromised agent can at worst cause an unnecessary deny, but can never unilaterally allow a genuine threat.

\subsection{Agentic ZTA Architecture}
\label{sec:overview}
Agentic-ZTA separates policy decision-making from enforcement,
following the NIST SP 800-207 reference model
\cite{rose2020nist,roy2026agenticztamultiagentarchitectureautonomous}.
A Policy Engine (PE) agent coordinates two groups of specialized
agents to continuously assess trust throughout active sessions. 

\textit{Core agents} are invoked first to identify
critical security threats.  If any core agent detects an attack, it issues a DENY, and the PE
agent triggers immediate enforcement without invoking
supporting agents or performing further trust evaluation.

\textit{Supporting agents} are invoked only when no core agent returns a DENY decision. A DENY from any core agent takes precedence and triggers immediate enforcement through the PEP, following a fail-safe approach consistent with Zero Trust principles. Otherwise, the PE combines agent assessments using a confidence-weighted trust algorithm to determine the final ALLOW or DENY decision \cite{roy2026agenticztamultiagentarchitectureautonomous}. Each agent grounds its assessment in relevant evidence retrieved through RAG from its designated knowledge sources, including policies, telemetry, logs, and threat intelligence. The complete architecture, agent specifications, and trust fusion algorithm are presented in our companion paper~\cite{roy2026agenticztamultiagentarchitectureautonomous}. For completeness, we summarize the trust fusion algorithm in the Appendix.

This paper focuses on evaluating the Agentic-ZTA architecture against concrete attack scenarios.

\textit{Inter-Agent Communication}
Agentic-ZTA follows a hub-and-spoke communication model,
where the PE agent coordinates communication
with specialized agents through asynchronous HTTP requests.
For each access request, the PE agent sends a structured JSON
message to the selected agents through their \texttt{analyze}
endpoints.
\section{Threat Modeling and Attack Taxonomy}
\label{sec:threatmodel}

\subsection{Adversary Profile and Capabilities}
\label{sec:adversary_profile}

We assume a network-level adversary consistent with Dolev-Yao model\cite{dolev}. The adversary can observe, intercept, modify and inject network packets. However, the adversary cannot break standard encryption or forge valid digital certificates. 
Instead, the adversary steals valid credentials, compromises endpoints remotely, or manipulates sensor readings. Our threat scenarios focus
on attacks that emerge after initial authentication,
when legitimate sessions are already active. These
scenarios highlight the limitations of one-time
authorization and emphasize the need for continuous
trust verification throughout active sessions, as
recommended by NIST Zero Trust Architecture~\cite{rose2020nist}.

\begin{figure*}[t]
  \centering
  \includegraphics[width=0.55\textwidth]{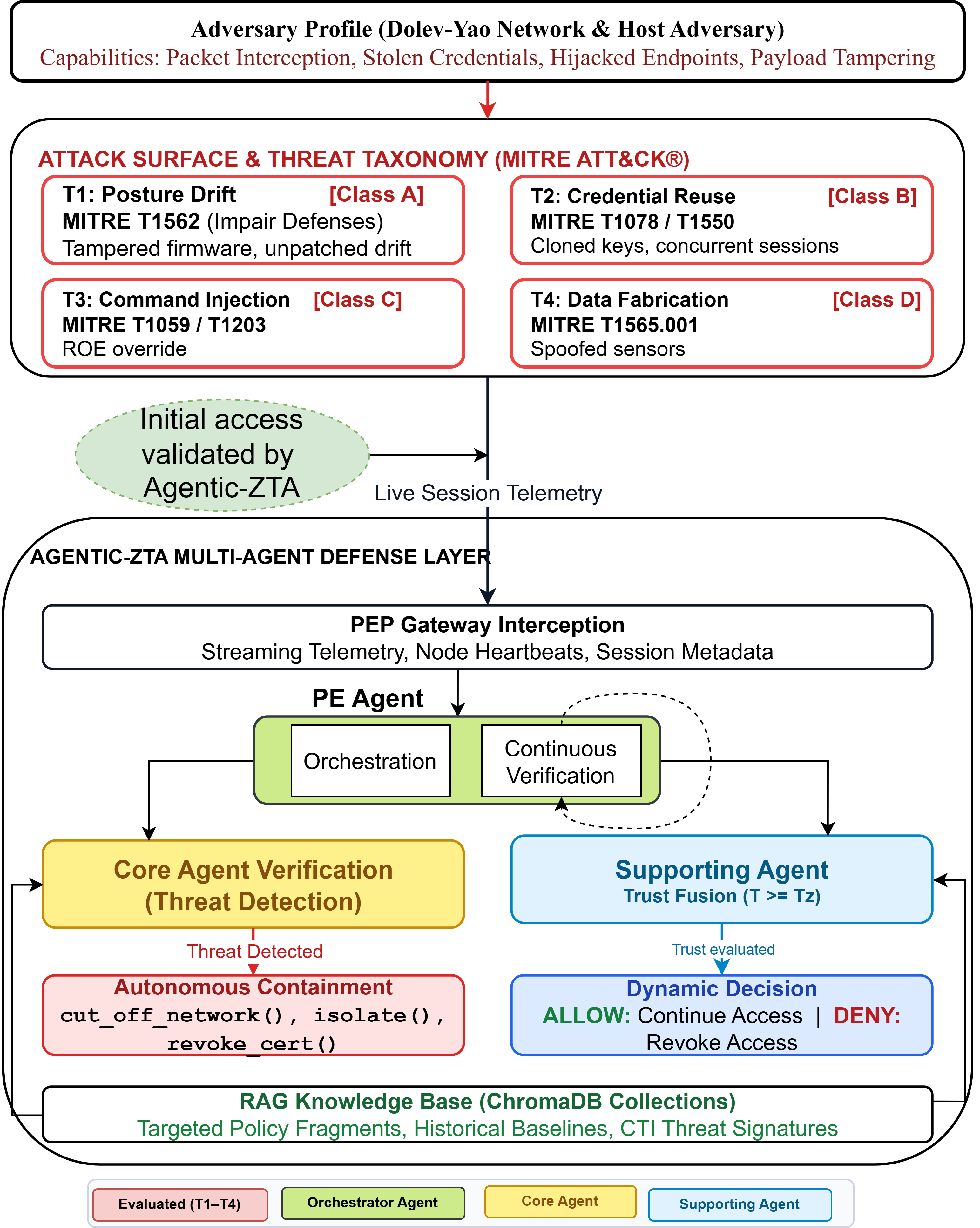}
  \caption{Agentic-ZTA threat model and multi-agent defense workflow. Top: Adversary capabilities and four post-authentication threat classes (T1: Posture Drift, T2: Credential Reuse, T3: Command Injection and
T4: Data Fabrication) mapped to MITRE ATT\&CK
techniques. Bottom: The Policy Engine (PE) coordinates continuous session verification through core and supporting agents, both of which ground their assessments in evidence retrieved through RAG. A DENY from any core agent triggers immediate enforcement; otherwise, the PE combines agent assessments using confidence-weighted trust algorithm and compares the resulting trust score against the zone-specific threshold ($T \geq \tau_z$) to determine whether access continues or is revoked.}
  \label{fig:threatmodel}
\end{figure*}

\subsection{Threat Taxonomy and Attack Mapping}
\label{sec:threat_taxonomy}

We model threat behavior using the MITRE ATT\&CK\textsuperscript{\textregistered} framework\cite{mitre2023}, categorizing threats into four distinct classes (Fig.~\ref{fig:threatmodel}). The four threat classes were evaluated in Section~\ref{sec:threatscenarios}:

\begin{enumerate}
  \item \textbf{T1: Device Posture Drift or Compromised device (Class~A):} Mapped to \textit{Impair Defenses} (T1562)~\cite{mitre2023}. A previously verified edge device experiences remote privilege escalation or firmware tampering mid-session\cite{hristozov2022toctou}, while continuing to transmit with valid credentials.
  
  \item \textbf{T2: Concurrent Credential Reuse (Class~B):} Mapped to \textit{Valid Accounts} (T1078) and \textit{Use Alternate Authentication Material} (T1550)~\cite{mitre2023}. Valid private keys are cloned to operate a rogue node concurrently with an authorized entity from a geographically inconsistent location~\cite{douceur2002sybil}.
  
  \item \textbf{T3: Insider Command Injection (Class~C):} Mapped to \textit{Command and Scripting Interpreter} (T1059) and \textit{Exploitation for Client Execution} (T1203)~\cite{mitre2023}. An authorized user account transmits an operational payload with unauthorized parameters that violate mission Rules of Engagement (ROE).
  
  \item \textbf{T4: Fabricated Sensor Telemetry (Class~D):} Mapped to \textit{Data Manipulation} (T1565.001)~\cite{mitre2023}. A physically captured sensor continues to authenticate legitimately but publishes synthetic, low-variance readings to mask tactical activity~\cite{illiano2015detecting}.
  \end{enumerate}
  

\subsection{Trust Boundaries and Scope}
\label{sec:trustboundaries}

The testbed defines trust boundaries across five network enclaves: Nation~A Tactical, Nation~B Tactical, Mission~HQ, Mission~Partner, and the Shared Data Fabric~\cite{rose2020nist, kott2016iobt}, as more detailed in Section \ref{sec:threatscenarios}. Distributed PEP gateways terminate each boundary. They extract live session telemetry and query the PE Agent. Each zone enforces an independent trust threshold $\tau_z$ to reflect its sensitivity requirements.

We assume that PEP gateways, the PE orchestrator, and local vector stores are securely deployed and uncompromised. Our evaluation focuses on network, device, and session-level attacks (T1--T4). Direct adversarial attacks against the agent framework itself such as direct prompt injection, indirect prompt injection\cite{perez2022promptinjection,greshake2023indirect} or RAG poisoning \cite{zou2024poisoning} fall outside of the scope of this study.

\section{Use Case Threat Scenarios}
\label{sec:threatscenarios}

\begin{figure*}[t]
  \centering
  \includegraphics[width=0.92\textwidth]{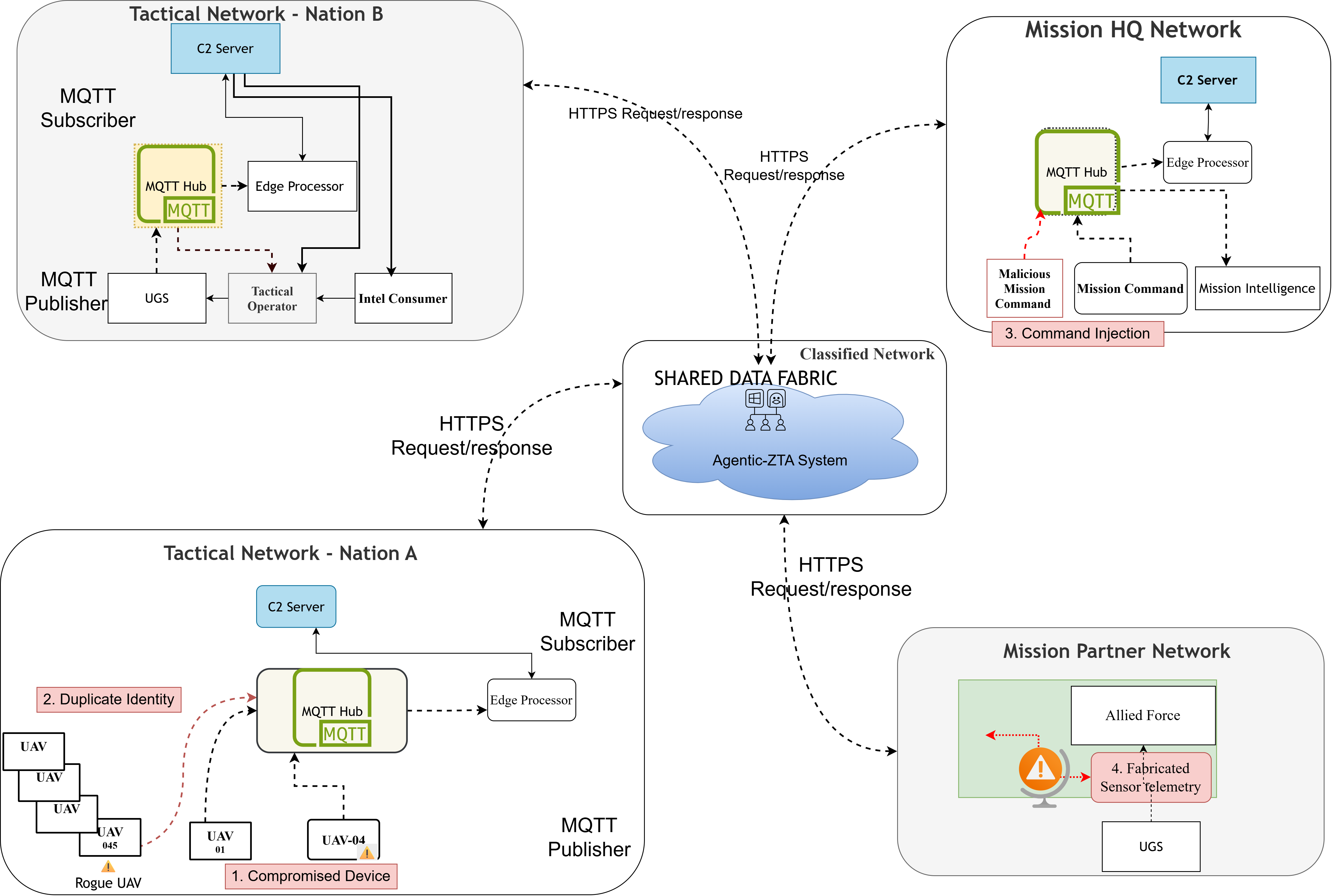}
  \caption{Five-zone IoBT coalition testbed topology. Distributed Policy Enforcement Point (PEP) intercept every access request and query the Policy Engine (PE) Agent for threat verification}
  \label{fig:testbed_topology}
\end{figure*}

To evaluate Agentic-ZTA, we deployed four representative threat scenarios within an Internet of Battlefield Things (IoBT) testbed (Fig.\ref{fig:testbed_topology}). The network connects five enclaves: Nation~A Tactical, Nation~B Tactical, Mission~HQ, Mission~Partner, and the Shared Data Fabric. 

In all four scenarios, the subject passes initial authentication. Initial access is granted because credentials, certificates, and user roles are authentic at session start. The threat emerges later in the session. These scenarios demonstrate how Agentic-ZTA detects post-authorization attacks and takes autonomous action. 
Note that the trust scores are calculated using the trust algorithm proposed in Roy et al \cite{roy2026agenticztamultiagentarchitectureautonomous}, as mentioned in the Appendix.

\subsection{Use Case 1: Device Compromise (Class A)}
\label{sec:uc1}

\textbf{Initial Access:} An unmanned aerial vehicle (\texttt{UAV-04}) in Nation~A establishes a telemetry stream to the Shared Data Fabric. During initial authentication, the UAV presents a
valid digital certificate and a verified firmware
integrity status. Upon successful verification,
access is granted.

\textbf{Attack Event:} After the session is established,
an adversary exploits an unpatched software
vulnerability on the UAV, compromising its system
integrity. The attack modifies critical configuration
files, causing the device's firmware integrity hash
to differ from its previously verified baseline,
despite the session remaining authenticated.

\textbf{Agentic-ZTA Detection Workflow:}
\begin{enumerate}
    \item During the active session, the PEP forwards
    updated UAV security posture information
    to the PE Agent for continuous trust evaluation.
    \item The PE Agent first invokes the core agents,
    which validate the UAV's identity, credentials,
    and threat indicators. Since no core agent
    returns a \texttt{DENY}, the evaluation proceeds
    to the supporting agents.
    \item The PE Agent then calls the supporting agents. The CDM Agent retrieves the UAV's expected firmware baseline via RAG and flags configuration drift.
    \item The confidence-weighted trust score drops below the zone threshold.
    \item The PE Agent issues a \texttt{DENY} decision. It calls \texttt{isolate\_subject()} to close the session and \texttt{cut\_off\_network()} to block the UAV.
\end{enumerate}

\subsection{Use Case 2: Duplicate Identity (Class B)}
\label{sec:uc2}
\textbf{Initial Access:} A reconnaissance UAV (\texttt{UAV-01}) operates within the Nation~A Tactical Network, holding an active, authenticated session with the local Command-and-Control (C2) server.

\textbf{Attack Event:} An adversary compromises \texttt{UAV-01} and obtains its private key and digital certificate. The stolen credentials are then installed on a rogue UAV (\texttt{UAV-045}) operating within the same tactical zone. While the legitimate \texttt{UAV-01} maintains an active session with the C2 server, the rogue UAV attempts to establish a separate session using the cloned credentials, resulting in concurrent authentication attempts under the same identity.

\noindent\textbf{Security Rule Evaluation:} Although the presented certificate is cryptographically valid, the PKI Agent detects its concurrent use across sessions originating from conflicting network contexts. By correlating active session records with identity security policies retrieved through RAG, the agent identifies a potential credential-cloning attack. The conflicting session evidence triggers a \texttt{DENY} verdict, which the PE Agent prioritizes for immediate enforcement.

\textbf{Agentic-ZTA Detection Workflow:}
\begin{enumerate}
    \item Upon receiving the new authentication
    request, the PE Agent invokes the core agents
    to evaluate identity, certificate validity,
    and potential security threats.
    \item The PKI Agent queries active session records in its RAG vector store. It discovers that the exact certificate fingerprint is already transmitting from an incompatible network address.
    \item Certificate cloning is a direct indicator of compromise. The PKI core agent immediately returns a DENY verdict ($d_{\text{PKI}} = 1$) with high confidence\cite{roy2026agenticztamultiagentarchitectureautonomous}.
    \item PE Agent terminates further evaluation without invoking supporting agents.
    \item The PE Agent halts the request. It executes \texttt{cut\_off\_network()} to suspend the connection and triggers \texttt{revoke\_credentials()} to blacklist the stolen certificate.
\end{enumerate}

\subsection{Use Case 3: Command Injection (Class C)}
\label{sec:uc3}

\textbf{Initial Access:} An authorized analyst at Mission~HQ establishes an authenticated session with the tactical network using the \texttt{Cmd-Analyst} role. The analyst is permitted to issue operational commands to units in Nation~B through the Shared Data Fabric.

\textbf{Attack Event:} An insider (or hijacked workstation) injects modified target coordinates into a command packet, redirecting the intended operation toward an unauthorized location. Although the command originates from a valid user session, the modified coordinates violate operational Rules of Engagement (ROE).

\textbf{Agentic-ZTA Detection Workflow:}
\begin{enumerate}
    \item The PE Agent first invokes the core agents
    to verify the analyst's identity, credentials,
    and relevant threat indicators. Since no core
    agent returns a \texttt{DENY}, the PE proceeds
    to evaluate the supporting agents.
     \item The Data Access Policy Agent retrieves
    relevant authorization policies and ROE
    constraints through RAG. It identifies that
    the modified target coordinates fall outside
    the permitted operational boundaries,
    indicating a policy violation.
    \item The SIEM Agent correlates the command activity with historical logs and identifies an unusual burst of commands, providing additional evidence of suspicious behavior.
    \item The PE Agent combines the agents' trust scores and confidence values through weighted trust fusion. The resulting trust score falls below the configured zone-specific threshold.
    \item The PE Agent halts the request issuing a \texttt{DENY} decision. It calles \texttt{isolate\_subject()} and prevent further malicious activity.
\end{enumerate}

\subsection{Use Case 4: Fabricated Sensor Telemetry (Class D)}
\label{sec:uc4}

\textbf{Initial Access:} An unattended ground sensor (UGS) periodically transmits acoustic and motion telemetry to Mission Partner forces using valid credentials.

\textbf{Attack Event:} Adversaries compromise the UGS and manipulate its telemetry output to conceal troop movements. Instead of reporting actual acoustic and motion activity, the compromised sensor continuously transmits fabricated, constant readings with zero variance, creating a false impression of inactivity.

\textbf{Agentic-ZTA Detection Workflow:}
\begin{enumerate}
    \item Core agents validate the sensor's identity and certificates. As no core agent returns \texttt{DENY}, the request proceeds to supporting agents.
    \item The PE Agent invokes the Activity and Logs Monitoring Agent, which retrieves historical telemetry patterns via RAG and compares them with the incoming sensor readings.
    \item The agent identifies near-zero variance ($\sigma^2 \approx 0$) over consecutive readings and inconsistencies with neighboring sensors, indicating potentially fabricated telemetry.
    \item The PE Agent combines the agents' assessments through confidence-weighted trust fusion. The resulting trust score falls below the zone-specific threshold.
    \item The PE Agent returns \texttt{DENY} and calls \texttt{isolate\_subject()}. The
    compromised UGS's session is terminated,
    and further telemetry transmission is blocked.
\end{enumerate}
\section{Experimental Evaluation}
\label{sec:eval}

\subsection{Testbed and Dataset Generation}
\label{sec:dataset}
The testbed was deployed on virtual machines (VMs) running Linux with multiple lightweight Linux
Containers (LXC) running within the VMs to host
the individual components. All agents shared a single locally hosted LLM backend, powered by \texttt{Llama 3.1:8B} through Ollama. Rather than deploying separate models for individual agents, the framework used a common LLM instance to support inference across all specialized agents.

We evaluate Agentic-ZTA using 602 labeled samples generated on the testbed. The dataset spans the four threat classes detailed in Section~\ref{sec:threatscenarios}. To thoroughly test the system against both obvious attacks and subtle anomalies, we applied stratified sampling across four distinct traffic conditions: strong threat signals, weak threat signals, noisy benign traffic, and clean baseline traffic.

Ground-truth labels were assigned by simulation scripts during generation. Across all evaluation metrics, \texttt{THREAT} as the positive class and
\texttt{BENIGN} as the negative class. 

Using
\texttt{all-MiniLM-L6-v2}~\cite{allMiniLML6v2}
embeddings and cosine similarity, we compared
$k \in \{1,3,5,7\}$. At $k=3$, Recall and Hit Rate
reached 1.0, with MRR of 0.9286 and nDCG of 0.9473.
Increasing $k$ provided no additional recall but
reduced precision. Thus, $k=3$ was selected to
balance retrieval coverage and contextual overhead,
although these findings are limited to the seven-query
evaluation set.

\subsection{Detection Quality}
\label{sec:detection_quality}

Table~\ref{tab:decision} summarizes the confusion counts and classification metrics for Agentic-ZTA across all four threat classes The evaluation uses stratified sampling across four traffic conditions: strong threat signals, weak threat signals, benign noisy traffic, and clean baselines. This structure ensures that the system is tested on obvious attacks as well as subtle, edge-case anomalies.

\begin{table*}[t]
\renewcommand{\arraystretch}{1.2}
\centering
\caption{Agentic-ZTA detection results: confusion counts and classification
  metrics across all four threat classes. THREAT\,=\,positive class.}
\label{tab:decision}
\footnotesize\setlength{\tabcolsep}{5pt}
\begin{tabular}{lccccccccc}
\toprule
\textbf{Class} &
  \textbf{TP} & \textbf{TN} & \textbf{FP} & \textbf{FN} &
  \textbf{Acc} & \textbf{Prec} & \textbf{Rec} &
  \textbf{F1} & \textbf{FPR} \\
\midrule
A: Compromised device ($n{=}141$)   & 89 & 47 & 5 & 0 & 0.965 & 0.947 & 1.000 & 0.973 & 0.096 \\
B: Duplicate identity ($n{=}141$)   & 66 & 69 & 1 & 5 & 0.957 & 0.985 & 0.930 & 0.957 & 0.014 \\
C: Command injection ($n{=}160$)    & 80 & 72 & 6 & 2 & 0.950 & 0.930 & 0.976 & 0.952 & 0.077 \\
D: Fabricated telemetry ($n{=}160$) & 98 & 55 & 6 & 1 & 0.956 & 0.942 & 0.990 & 0.966 & 0.098 \\
\midrule
\textbf{Overall ($n{=}602$)} & \textbf{333} & \textbf{243} & \textbf{18} & \textbf{8}
  & \textbf{0.957} & \textbf{0.949} & \textbf{0.977} & \textbf{0.962} & \textbf{0.069} \\
\bottomrule
\end{tabular}
\end{table*}

\subsubsection{Class A: Compromised Device}
Agentic-ZTA identified all 89 compromised device events without a single false negative, achieving a 100\% recall rate. It produced 5 false positives out of 141 requests, reaching 96.5\% accuracy and an F1-score of 0.973. In operational networks, eliminating false negatives is critical. The framework ensures that hijacked endpoints cannot remain active after post-authentication posture drift.

\subsubsection{Class B: Duplicate Identity}
For credential reuse and certificate cloning, the framework achieved 95.7\% accuracy and 98.5\% precision. It recorded the lowest false positive rate across all categories at 1.4\%, with only a single false alarm across 141 samples. High precision is vital in tactical deployments. It ensures that friendly mission units are not locked out of communications by mistake.

\subsubsection{Class C: Command Injection}
Agentic-ZTA achieved 95.0\% accuracy and 97.6\% recall on command injection attacks. The system successfully flagged 80 true positives, with 6 false positives and 2 false negatives. The two missed threats occurred under weak-signal conditions where payload variations closely mirrored benign commands. Nonetheless, the 0.952 F1-score demonstrates that content-aware inspection reliably catches malformed payloads and authorization overrides.

\subsubsection{Class D: Fabricated Sensor Telemetry}
For fabricated sensor telemetry attacks, the framework achieved 95.6\% accuracy, 99.0\% recall and an F1-score of 96.6\%. It detected 98 of the 99 malicious events, missing only one instance. Among 61 benign events, 55 were correctly classified, while six
were incorrectly flagged as threats, resulting in a false positive rate of 9.8\%. These results demonstrate the framework's effectiveness in detecting fabricated sensor telemetry while maintaining a relatively low false positive rate.

\subsubsection{Overall Performance}
Across all 602 evaluation samples, Agentic-ZTA delivered 95.7\% overall accuracy, 94.9\% precision, and 97.7\% recall. The overall false positive rate was kept at 6.9\%, leading to an aggregate F1-score of 0.962. These metrics confirm that coordinated multi-agent reasoning provides dependable detection across varied operational scenarios, balancing high sensitivity with a low false alarm rate.
\subsection{Performance Evaluation}
\label{sec:perf}

We evaluate Agentic-ZTA across three key performance metrics: Round-Trip Latency (RTL), PE Agent execution time and throughput. Measurements were collected on the containerized testbed under concurrent request batches $n \in \{1, 5, 10, 20, 30, 40, 50, 60\}$. 

Timing begins the moment the PEP intercepts and dispatches a normalized request to the PE Agent, and concludes when the PEP receives the policy verdict and executes enforcement. Total RTL is divided into two primary parts:
\begin{enumerate}
    \item \textbf{PE Processing Time ($\text{PE}$):} The duration of orchestrator reasoning, sub-agent invocations, and trust fusion calculations.
    \item \textbf{System Overhead ($\text{OH}$):} The auxiliary latency from vector database similarity searched (RAG retrieval), PEP request normalization,  inter-container network transit and tool calling.
\end{enumerate}
\begin{figure}[htbp]
\centering
\includegraphics[width=\columnwidth]{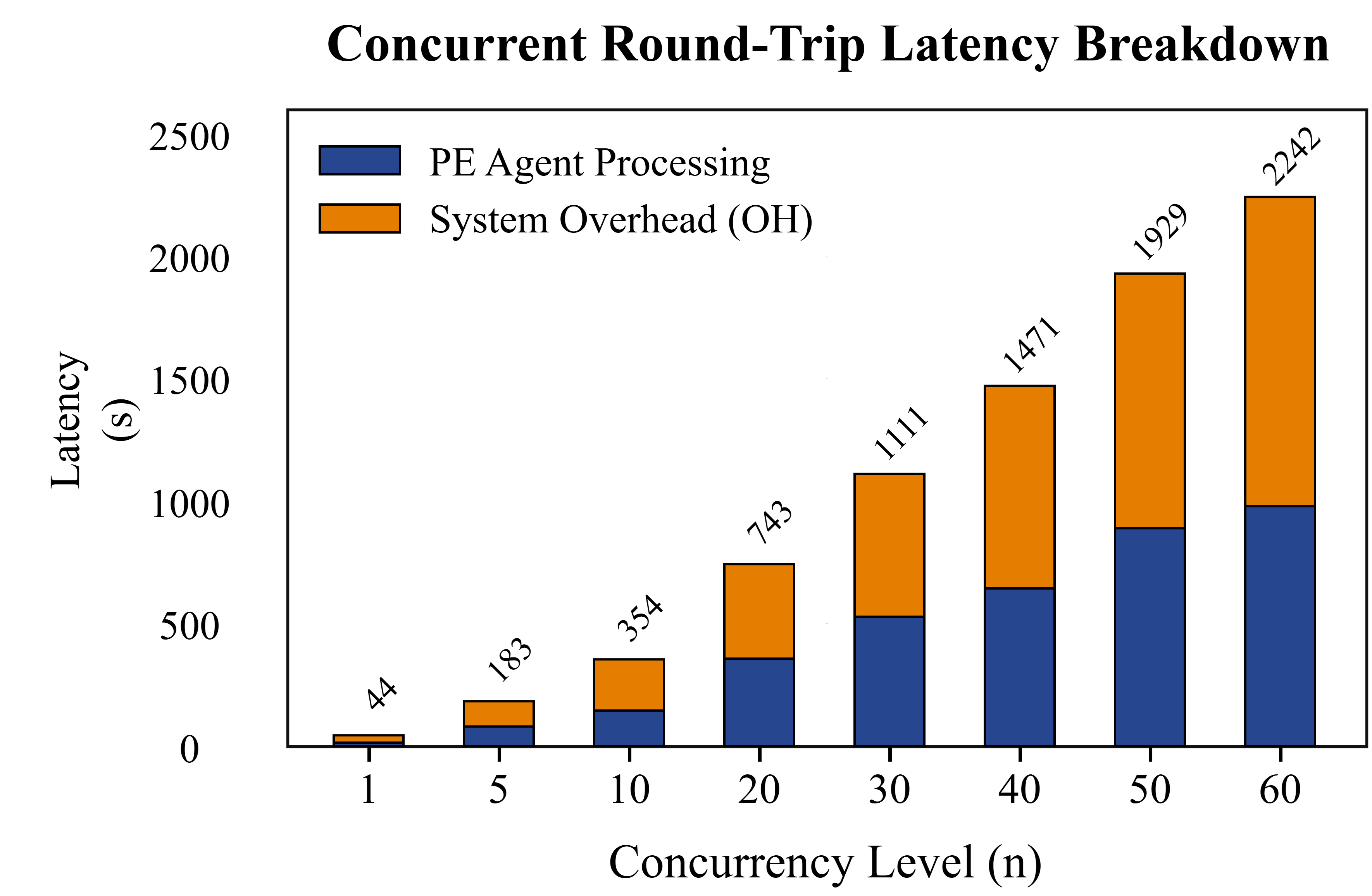}
\caption{Agentic-ZTA performance characteristics across concurrency levels $n \in \{1, \dots, 60\}$: Decomposition of Round-Trip Latency into PE Agent processing time and system overhead.}
\label{fig:performance_evaluation}
\end{figure}
\subsubsection{Round-Trip Latency}
Table~\ref{tab:rtl_real} presents the mean latency profile and request success rate as concurrency scales from $n=1$ to $n=60$.
\begin{table}[t]
\renewcommand{\arraystretch}{1.15}
\caption{Agentic-ZTA round-trip latency (RTL), execution
breakdown, and throughput across concurrency levels.
All latency values are in seconds. SR = Success Rate.}
\label{tab:rtl_real}
\centering
\footnotesize
\setlength{\tabcolsep}{4pt}
\begin{tabular}{crrrrrr}
\toprule
\textbf{$n$} &
\textbf{SR} &
\textbf{RTL} &
\textbf{PE} &
\textbf{OH} &
\textbf{s/req} &
\textbf{req/min} \\
\midrule
 1 & 100\% &   44.56 &  18.92 &   25.64 & 44.56 & 1.35 \\
 5 & 100\% &  183.26 &  82.24 &  101.02 & 36.65 & 1.64 \\
10 & 100\% &  354.48 & 141.75 &  212.73 & 35.45 & 1.69 \\
20 & 100\% &  743.81 & 357.77 &  386.04 & 37.19 & 1.61 \\
30 &  97\% & 1111.89 & 528.39 &  583.50 & 37.06 & 1.62 \\
40 &  99\% & 1471.34 & 648.51 &  822.83 & 36.78 & 1.63 \\
50 & 100\% & 1929.29 & 894.09 & 1035.20 & 38.59 & 1.55 \\
60 & 100\% & 2242.39 & 980.64 & 1261.74 & 37.37 & 1.61 \\
\bottomrule
\multicolumn{7}{l}{\footnotesize
OH = Overhead (vector retrieval + PEP mediation + network I/O).}
\end{tabular}
\end{table}
At single request load ($n=1$), Agentic-ZTA achieves a mean RTL of 44.56\,s, with PE reasoning taking 18.92\,s and system overhead accounting for 25.64\,s. As concurrent load scales to $n=60$, mean RTL reaches 2{,}242.39\,s due to resource competition across containerized microservices. 

Across all evaluation tiers, system overhead consistently represents 51.9\% to 60\% of total round-trip latency, while PE agent reasoning accounts for the remaining 40\% to 48\%. The overhead growth is primarily driven by concurrent ChromaDB vector lookups and inter-process socket I/O rather than policy deadlocks. The evaluation pipeline demonstrated high reliability under load, maintaining a 100\% success rate across most concurrency tiers and dipping only slightly to 97\% at $n=30$ and 99\% at $n=40$.
\subsubsection{Throughput}

The calculated throughput remains relatively stable across
increasing concurrency levels, ranging from 1.35 to
1.69\,req/min. At $n=1$, throughput is 1.35\,req/min,
increasing to 1.64\,req/min at $n=5$ and reaching its
maximum of 1.69\,req/min at $n=10$. Beyond $n=10$,
throughput stabilizes within 1.55--1.63\,req/min across
$n \in \{20,30,40,50,60\}$, indicating that increasing
concurrency does not yield substantial additional
throughput.

Although round-trip latency increases from 44.56\,s
at $n=1$ to 2242.39\,s at $n=60$, the framework
maintains a success rate of 97--100\% across all
concurrency levels. These findings suggest that the
multi-agent orchestration pipeline remains operational
under increasing workloads, but experiences limited
throughput scalability. The growing latency highlights
the computational and communication overhead associated
with concurrent agent execution, emphasizing the need
for further optimization to support time-sensitive
Zero Trust enforcement.

These findings complement our three research questions.
Agentic-ZTA's two-stage core/supporting agent design
enables continuous verification while maintaining high
detection accuracy and a low false-positive rate (RQ1).
RAG grounding supports evidence-based and auditable
access-control decisions through retrieved security
policies and threat intelligence (RQ2). Finally, the
latency and throughput evaluation demonstrates the
framework's ability to process concurrent requests
up to $n=60$, while revealing that orchestration
overhead and increasing response latency remain
important challenges for achieving real-time autonomous
Zero Trust enforcement (RQ3).

\section{Conclusion}
\label{sec:conclusion}
This paper extends the Agentic-ZTA framework to support
post-authentication threat detection and autonomous
mitigation in Zero Trust environments. The Policy Engine
(PE) coordinates core and supporting agents, each
grounding its assessments in security evidence retrieved
through RAG, including policies, telemetry, system logs,
and threat intelligence. A DENY from any core agent triggers immediate enforcement, while requests without a core-agent DENY undergo confidence-weighted trust fusion to determine whether access should continue or be revoked.

We evaluated Agentic-ZTA in a virtualized Internet of Battlefield Things (IoBT) testbed across four post-authentication attack scenarios: device compromise, duplicate identity, command injection, and fabricated sensor telemetry. Across 602 labeled samples, the framework achieved 95.7\% accuracy, 94.9\% precision, 97.7\% recall, and a 96.2\% F1-score, with a false positive rate of 6.9\%. Recall remained above 93\% and the false positive rate below 10\% across all four threat classes. These findings demonstrate the feasibility of coordinated, RAG-grounded multi-agent assessment for detecting attacks that emerge after initial authentication.

As a PoC implementation, the current evaluation
focuses on event-level detection rather than
continuous session-level performance in operational
environments. Future research will investigate reducing detection-to-containment latency, false-isolation rates, and improving performance. We also plan to examine the framework's resilience against agent-targeted attacks including prompt injection, RAG knowledge-base poisoning, and malicious agent responses.

\section*{Acknowledgment}

This work is partially supported and developed under the National Science Foundation Research Traineeship (NRT) award \# 2346001, NSF grant \# 2416990, and National Security Agency award H98230-24-1-0102 at Tennessee Tech University.

\bibliographystyle{IEEEtran}
\bibliography{references}
\appendix
\section*{Trust Algorithm \cite{roy2026agenticztamultiagentarchitectureautonomous} }
\label{sec:trust}
The PE Agent receives an independent assessment from each invoked agent, and these assessments can differ in score and confidence. A trust algorithm converts them into one auditable ALLOW or DENY decision. It addresses three needs. First, it gives the PE Agent a deterministic, reproducible fusion step, so the final decision does not rest on LLM judgment alone. Second, it weights each assessment by the agent's stated confidence, so uncertain agents influence the decision less. Third, it enforces the default-deny principle: a core-agent DENY overrides fusion, and an empty agent set defaults to DENY\cite{saltzer1975protection}. 

\begin{algorithm}[htbp]
  \caption{Trust Algorithm}
  \label{alg:trust}
  \begin{algorithmic}[1]
    \REQUIRE Access request $q$, core agent set $\mathcal{C}$, supporting agent set $\mathcal{S}$,
      destination zone $z(q)$, zone threshold $\tau_{z(q)}$
    \ENSURE Decision $\in$ \{ALLOW, DENY\} with provenance $\Pi$
    \STATE Invoke $\mathcal{C}$ in parallel for $q$, collect triples
      $\{\langle d_i, s_i, c_i \rangle\}_{i \in \mathcal{C}_q}$, where
      $\mathcal{C}_q \subseteq \mathcal{C}$ is the set of core agents that responded
    \IF{$|\mathcal{C}_q| = 0$}
      \RETURN $\langle \text{DENY},\, \Pi\!=\!\{\text{no core agent, fail-safe default}\} \rangle$
    \ENDIF
    \FORALL{$i \in \mathcal{C}_q$}
      \IF{$d_i = 1$}
        \RETURN $\langle \text{DENY},\, \Pi\!=\!\{\text{denied by } a_i\} \rangle$
      \ENDIF
    \ENDFOR
    \STATE Invoke $\mathcal{S}$ in parallel for $q$, collect triples
      $\{\langle d_i, s_i, c_i \rangle\}_{i \in \mathcal{S}_q}$
    \STATE $\mathcal{A}_q \leftarrow \mathcal{C}_q \cup \mathcal{S}_q$
    \STATE Compute $T$ via Eq.\eqref{eq:trust}
    \IF{$T \geq \tau_{z(q)}$}
      \RETURN $\langle \text{ALLOW},\, \Pi\!=\!\{T, \tau_{z(q)}\} \rangle$ \hfill Eq.\eqref{eq:decision}
    \ELSE
      \RETURN $\langle \text{DENY},\, \Pi\!=\!\{T, \tau_{z(q)}\} \rangle$
    \ENDIF
  \end{algorithmic}
\end{algorithm}
\subsection{Inputs and Notation}
For an access request $q$, invocation proceeds in two stages. The PE agent first invokes the
\textit{core} agents $\mathcal{C}\subset\{a_1,\ldots,a_8\}$ in parallel, yielding responses from $\mathcal{C}_q\subseteq\mathcal{C}$. Each
$a_i\in\mathcal{C}_q$ returns a triple $\langle d_i,s_i,c_i\rangle$, where $d_i\in\{0,1\}$ is its
recommended action ($1{=}$ DENY), $s_i\in[0,1]$ is its \textit{trust score} (higher $=$ more
trustworthy), and $c_i\in[0,1]$ is its self-reported confidence. A DENY action from any core agent
is final and is directly enforceable by the PEP. The \textit{supporting} agents
$\mathcal{S}=\{a_1,\ldots,a_8\}\setminus\mathcal{C}$ are not invoked in this case, and trust fusion
is not performed. Only if no core agent returns DENY does the PE agent invoke $\mathcal{S}$ in
parallel, yielding $\mathcal{S}_q\subseteq\mathcal{S}$, each returning a triple in the same format.
We write $\mathcal{A}_q = \mathcal{C}_q \cup \mathcal{S}_q$ for the full set of agents that
responded for query $q$. $\tau_z\in[0,1]$ is the zone-specific trust threshold assigned to the
destination zone $z$.
\subsection{Aggregated Trust Score Calculation}
When no core agents issue a DENY, the aggregate trust score $T$ is the confidence-weighted mean of trust scores across \textit{all} invoked agents:
\begin{equation}
  T = \frac{\displaystyle\sum_{i \in \mathcal{A}_q}
            c_i\, s_i}
           {\displaystyle\sum_{i \in \mathcal{A}_q} c_i}.
  \label{eq:trust}
\end{equation}

\subsection{Final Trust Decision}
Algorithm~\ref{alg:trust} presents the complete trust fusion procedure. Two decision branches are evaluated in priority order.

\textit{Fail-safe default.}
If no core agents are invoked for a given request, the system returns DENY immediately, consistent with the fail-safe default principle~\cite{saltzer1975protection}.

\textit{Core-agent DENY.}
If any agent $a_i \in \mathcal{A}_q \cap \mathcal{C}$ recommends denial ($d_i = 1$), the system issues a DENY decision immediately, without waiting for the remaining agents' assessments. IAM, PKI, and Threat Detection act as core agents. A DENY from any one of these agents applies to cases such as a confirmed identity anomaly, a compromised certificate, or an active threat, and the agent enforces the DENY action directly. Trust fusion does not run in these cases, and $T$ is undefined. This follows the fail-safe default principle~\cite{saltzer1975protection}.

\textit{Threshold decision:}
Otherwise, the final decision is determined by the trust threshold $\tau_z$ of the zone hosting the requested resource:
\begin{equation}
  \mathrm{Decision}(q) =
  \begin{cases}
    \mathrm{ALLOW}, & T \geq \tau_z, \\
    \mathrm{DENY},  & T < \tau_z.
  \end{cases}
  \label{eq:decision}
\end{equation}
Stricter zones have a higher trust threshold: the same request that is allowed at $\tau_z{=}0.70$ in a low-sensitivity zone is denied against $\tau_z{=}0.85$ in a high-sensitivity zone.

Every decision is accompanied by a provenance record $\Pi$ containing $T$ (when computed) and the agentic rationale.

\subsection{Continuous validation} Once the PE agent grants access, the session is not treated as a
one-time decision. Session $k$ granted at time $t_0$ remains subject to
periodic re-evaluation at interval $\Delta t = 10\ \text{min}$: at
each checkpoint $t_j = t_0 + j\Delta t$, the PE agent re-invokes the
same agent set $\mathcal{A}_q = \mathcal{C}_{\mathrm{q}} \cup
\mathcal{S}_{\mathrm{q}}$ against the session's current
state and recomputes trust $T_j$ via Eq.~\eqref{eq:trust}. 


\end{document}